\documentclass[a4paper,11pt]{article}
\usepackage{jheppub} 
\usepackage{lineno}
\usepackage[normalem]{ulem}
\usepackage{float}
\title{\boldmath Torsional Carroll Supergravity}

\author[a]{Francisco Barriga,}
\author[b,c]{Patrick Concha,}
\author[d,e]{Nelson Merino,}
\author[f,g,c]{Lucrezia Ravera}
\author[b,c]{and Evelyn Rodríguez}

\affiliation[a]{\footnotesize Departamento de Física,
Universidad del Bío-Bío,\\
Casilla 5-C, Concepción, Chile.}

\affiliation[b]{\footnotesize Departamento de Matemática y Física Aplicadas,
Universidad Católica de la Santísima Concepción,\\
Alonso de Ribera 2850, Concepción, Chile.}

\affiliation[c]{\footnotesize Grupo de Investigación en Física Teórica, GIFT,
Universidad Católica de la Santísima Concepción,\\
Alonso de Ribera 2850, Concepción, Chile.}

\affiliation[d]{\footnotesize Instituto de Ciencias Exactas y Naturales,
Universidad Arturo Prat,\\
Playa Brava 3265, 1111346 Iquique, Chile.}

\affiliation[e]{\footnotesize Facultad de Ciencias,
Universidad Arturo Prat,\\
Avenida Arturo Prat Chacón 2120, 1110939 Iquique, Chile.}

\affiliation[f]{\footnotesize DISAT, Politecnico di Torino,\\
Corso Duca degli Abruzzi 24, 10129 Torino, Italy.}

\affiliation[g]{\footnotesize Istituto Nazionale di Fisica Nucleare (INFN),
Section of Torino,\\
Via P. Giuria 1, 10125 Torino, Italy.}

\emailAdd{francisco.barriga2410@alumnos.ubiobio.cl, patrick.concha@ucsc.cl, nemerino@unap.cl, lucrezia.ravera@polito.it, erodriguez@ucsc.cl}

\abstract{We construct the minimal $\mathcal{N}=1$ and the extended $\mathcal{N}=2$ supersymmetric extensions of three-dimensional Carrollian Mielke-Baekler gravity in the Chern-Simons formulation. 
Starting from the corresponding relativistic Mielke-Baekler superalgebras, we perform direct ultra-relativistic contractions and derive Carrollian superalgebras admitting non-degenerate invariant bilinear forms.
These allow us to construct well-defined ultra-relativistic Chern-Simons supergravity actions without enlarging the starting relativistic superalgebras or resorting to algebra expansions. The resulting theories are characterized by two parameters $p$ and $q$, which control spatial rotation and Carroll boost curvatures and the on-shell temporal supertorsion, respectively. When $q=0$, the temporal supertorsion vanishes on-shell, although gravitino bilinears can still source the bosonic temporal torsion. Particular choices of these parameters reproduce AdS-Carroll supergravity and its flat limit, together with a torsional branch with vanishing spatial rotation and Carroll boost curvatures. Our results provide a unified framework for studying the interplay between torsion and supersymmetry in Carrollian geometries.}

\begin{document}
\maketitle
\flushbottom

\section{Introduction}

Carrollian physics has attracted considerable attention in recent years, providing a natural framework for describing ultra-relativistic (UR) systems and the intrinsic geometry of null hypersurfaces. Carrollian symmetries and geometries arise in a variety of contexts, including tensionless strings and warped conformal field theories \cite{Hofman:2014loa,Bagchi:2013bga,Bagchi:2018wsn}, asymptotically flat gravity and flat-space holography, as well as black-hole horizons \cite{Duval:2014uva,Hartong:2015xda,Hartong:2015usd,Bagchi:2016bcd,Penna:2018gfx,Donnay:2019jiz,Ciambelli:2019lap,Grumiller:2019fmp,Perez:2021abf,Donnay:2022aba,Perez:2022jpr,Fuentealba:2022gdx,Campoleoni:2022wmf,Freidel:2022vjq,Saha:2023hsl,Salzer:2023jqv,Nguyen:2023vfz,deBoer:2023fnj,Ecker:2023uwm,Donnay:2023mrd,Bagchi:2023cen,Bagchi:2023cfp,Bekaert:2024itn,Bagchi:2024rje}. From the gravitational perspective, Carrollian theories can be obtained through the UR limit $c\rightarrow0$ of relativistic gravity \cite{Bergshoeff:2017btm}. 
The UR limit has also been applied to the bosonic sector of NS-NS and
heterotic supergravity \cite{Ballesteros:2026bqe}, including higher-derivative corrections \cite{Lescano:2026hxd}
and cosmological solutions \cite{Ballesteros:2026saq}.
Moreover, Carrollian limits may enhance gauge symmetries, as exemplified by Carroll-Weyl symmetry in null string theory \cite{Sheikh-Jabbari:2026cnj,Sheikh-Jabbari:2026vqh,Sheikh-Jabbari:2026tpf,Sheikh-Jabbari:2026kwr,Sheikh-Jabbari:2026rcr,Sheikh-Jabbari:2026nez}.
In three spacetime dimensions,
gravity admits a Chern-Simons (CS) gauge-theoretic formulation \cite{Witten:1988hc}, which has also been extended to Carrollian and non-Lorentzian settings \cite{Matulich:2019cdo,Ravera:2019ize,Ali:2019jjp,Gomis:2019nih,Concha:2021jnn,Concha:2023bly,Concha:2024dap,Aviles:2024llx,Aviles:2025ygw,Concha:2025vhd}. 
Supersymmetric extensions have been developed within this framework, including AdS-Carroll supergravity and its flat limit \cite{Ravera:2019ize,Ali:2019jjp,Concha:2024dap}.

An important generalization of three-dimensional gravity is provided by the Mielke-Baekler (MB) model \cite{Mielke:1991nn,Baekler:1992ab}. Besides the Einstein-Hilbert and cosmological terms, the MB action contains the Lorentz and translational CS terms, allowing both curvature and torsion to be present. 
The model admits a CS gauge-theoretic formulation \cite{Blagojevic:2003vn,Cacciatori:2005wz,Geiller:2020edh}. 
The MB model has also been studied in various contexts, including black-hole thermodynamics and asymptotic symmetries \cite{Blagojevic:2003uc,Blagojevic:2006hh}, higher-spin extensions \cite{Peleteiro:2020ubv}, holography \cite{Klemm:2007yu,Blagojevic:2013bu}, and, more recently, the dynamics of massive and massless particles in MB geometries \cite{Batlle:2026ims}. 
In particular, the underlying symmetry algebra can be expressed in terms of two parameters $p$ and $q$, providing a convenient framework for investigating non-Lorentzian limits \cite{Concha:2023ejs,Barriga:2026awj}.
The UR limit of the MB gravity model leads to the Carrollian MB (C-MB) gravity \cite{Concha:2025vhd}, a three-dimensional CS theory in which non-vanishing temporal Carrollian torsion can coexist with curvature. 
Remarkably, the corresponding invariant bilinear form remains non-degenerate without requiring additional generators. 
Such situation is quite different from the non-relativistic (NR) realm, in which the inclusion of additional $U\left(1\right)$ generators in the relativistic counterpart is required in order to recover non-degeneracy in the NR regime \cite{Bergshoeff:2016lwr,Aviles:2018jzw,Concha:2019dqs,Concha:2019mxx,Concha:2020ebl,Concha:2020tqx,Bergshoeff:2020fiz,Concha:2022you,Concha:2024vql}. The C-MB model also accommodates  different Carrollian gravity theories for particular choices of $p$ and $q$, while providing a geometric interpretation of temporal torsion in terms of the non-affinity of null generators \cite{Concha:2025vhd}. 

A natural question is then whether the torsional structure of the C-MB gravity \cite{Concha:2025vhd} admits a supersymmetric extension. In particular, it is worth exploring whether such an extension can be obtained through a direct UR contraction while preserving the non-degeneracy of the invariant bilinear form.
This requires a consistent contraction of the supercharges and the closure of the resulting superalgebra, ensuring the existence of a well-defined CS supergravity action. 
Three-dimensional MB supergravity in its CS formulation \cite{Giacomini:2006dr,Barriga:2026awj} provides a natural relativistic starting point for this problem. Interestingly, in the NR regime, the construction of a consistent MB supergravity theory required an algebra expansion \cite{deAzcarraga:2002xi,deAzcarraga:2007et,Izaurieta:2006zz} rather than a direct contraction \cite{Barriga:2026awj}.

Motivated by these considerations, in this work we construct supersymmetric extensions of the C-MB gravity model. 
We first derive the minimal $\mathcal{N}=1$ Carrollian MB superalgebra by performing an In\"on\"u-Wigner (IW) contraction of its relativistic counterpart, together with the corresponding contraction of the invariant bilinear form. 
The resulting invariant tensor remains non-degenerate without introducing additional auxiliary generators, allowing us to construct a well-defined $\mathcal{N}=1$ CS supergravity action whose bosonic sector reproduces C-MB gravity. 
The resulting theory is characterized by the parameters $(p,q)$, which govern the spatial rotation and Carroll boost curvatures and the temporal supertorsion, respectively. In particular, when $q=0$, the temporal supertorsion vanishes on-shell, while the gravitino bilinear can still source the bosonic temporal torsion.

We then extend the construction to $\mathcal{N}=2$. Starting from the corresponding relativistic MB superalgebra and performing an appropriate UR limit, we obtain an extended Carrollian MB superalgebra containing two supercharges and additional internal generators.
As in the minimal case, a direct UR contraction yields a non-degenerate invariant tensor, allowing us to construct the associated $\mathcal{N}=2$ CS supergravity action without resorting to an algebra expansion procedure. The extended theory involves two Majorana gravitini whose bilinears enter the temporal supercurvatures and the curvature associated with the additional bosonic generator $U$ through different combinations. For particular values of $p$ and $q$, both constructions recover the known AdS-Carroll and flat Carrollian supergravity theories \cite{Ravera:2019ize,Ali:2019jjp,Concha:2024dap}, together with a torsional branch inherited from the C-MB model \cite{Concha:2025vhd,Barriga:2026awj}.

The remainder of this paper is organized as follows. Section \ref{sec2} provides a brief review of the relativistic MB supergravity theory in its CS formulation. 
Sections \ref{sec3} and \ref{sec4} develop the minimal and extended Carrollian MB supergravity theories, respectively, including their underlying superalgebras, CS actions and field equations.
Finally, Section \ref{Ccls} concludes our work with a brief summary and comments on possible future developments.  
Our conventions are collected in Appendix \ref{app:conventions}.


\section{Mielke-Baekler supergravity}\label{sec2}
The minimal supersymmetric extension of the three-dimensional MB model was originally introduced in \cite{Giacomini:2006dr} through a duality map between different gravity theories. 
An equivalent CS formulation based on an MB superalgebra was subsequently developed in \cite{Barriga:2026awj}. 
Here, we briefly review the main ingredients of this formulation relevant for the UR limit.

The model is based on an $\mathcal{N}=1$
supersymmetric extension of the MB algebra, spanned by the Lorentz generators $J_A$, the translational generators $P_A$, and the fermionic charges $Q_\alpha$, with $A=0,1,2$ rigid Lorentz indices and $\alpha=1,2$ the spinorial index. 
These generators satisfy the following non-vanishing (anti)commutators:
\begin{align}
\left[J_{A},J_{B}\right]&=\epsilon_{ABC} J^{C}\,,\notag\\
\left[J_{A},P_{B}\right]&=\epsilon_{ABC} P^{C}\,,\notag\\
\left[P_{A},P_{B}\right]&=\epsilon_{ABC} \left(pJ^{C}+qP^{C}\right)\,, \notag \\
\left[J_{A},Q_{\alpha}\right]&=-\frac{1}{2}(\gamma_A)_{\alpha}^{\ \beta}Q_\beta\,, \notag\\
\left[P_{A},Q_{\alpha}\right]&=-\frac{\varepsilon_{+}}{2}(\gamma_A)_{\alpha}^{\ \beta}Q_\beta\,, \notag\\
\{Q_{\alpha},Q_{\beta}\}&=-\left(\gamma^{A}C\right)_{\alpha\beta}\left(\varepsilon_{-}J_A+P_A\right)\,,\label{N1MB}
\end{align}
where $\gamma^{A}$ are Dirac matrices in three spacetime dimensions, $C$ is the charge conjugation matrix, satisfying $C^{T}=-C$ and $C\gamma^{A}=(C\gamma^{A})^{T}$, and $\varepsilon_{\pm}$ is defined as 
\begin{equation}
\varepsilon_{\pm}:=\sqrt{p+\frac{q^2}{4}}\pm\frac{q}{2}\,.\label{rmasmen}
\end{equation}
The parameters $p$ and $q$ characterize the curvature and torsion sectors of the MB theory and are related to the coupling constants of the CS action, as we shall see below. In particular, setting $p=q=0$ reduces the MB superalgebra to the three-dimensional Poincaré superalgebra, corresponding to the vanishing cosmological constant limit of minimal supergravity.

We introduce
the gauge connection one-form for MB supergravity in this basis,
\begin{equation}
A= W^{A}J_{A}+E^{A} P_{A}+\bar{\Psi}\,Q\,,\label{GC}
\end{equation}
where $W^A$ denotes the spin connection, $E^A$ represents the dreibein, while $\Psi$ is the Majorana gravitino gauge field. 
For coupling constants satisfying
$\mu_{1}^{2}-\mu_{2}(p\mu_{2}+q\mu_{1})\neq0$
\cite{Geiller:2020edh}, the MB superalgebra \eqref{N1MB}
admits the non-degenerate invariant bilinear form presented
in \cite{Barriga:2026awj}, whose non-vanishing components are
\begin{align}
\langle J_{A}J_{B} \rangle &= \mu_{2} \eta_{AB}\,, \notag\\ 
\langle J_{A}P_{B} \rangle &= \mu_{1} \eta_{AB}\,, \notag\\
\langle P_{A}P_{B} \rangle &= \left(p\mu_{2}+q\mu_{1}\right) \eta_{AB}\,, \notag\\
\langle Q_{\alpha}Q_{\beta}\rangle &= 2\left(\varepsilon_{-}\mu_2+\mu_1\right)C_{\alpha\beta}\,.\label{IT1}
\end{align}
Considering the connection one-form \eqref{GC} and the invariant tensor \eqref{IT1} into the standard CS action,
\begin{eqnarray}
I_{\text{CS}}&=& \int \left\langle AdA+\frac{2}{3}A^{3}\right\rangle \,, \label{CS}
\end{eqnarray}
we obtain the MB supergravity action,
\begin{align}
I_{\text{sMB}}=\int\Big[&\frac{\mu_{0}}{3}\epsilon_{ABC}E^{A}E^{B}E^{C}+2\mu_{1} E_{A}R^{A}+\mu_{2}\left( W^A d W_A + \frac{1}{3}\epsilon^{ABC}W_A W_B W_C\right)\notag\\
&+\mu_{3} E_{A}T^{A}-2(\mu_{1}+\varepsilon_{-}\mu_2)\bar{\Psi}\nabla\Psi\Big]\,,\label{N=1SMB}
\end{align}
where
\begin{align}
R^{A}&=d W^{A}+\frac{1}{2}\epsilon^{ABC}W_{B}W_{C}\,,\notag\\
T^{A}&=dE^{A}+\epsilon^{ABC}W_{B}E_{C}\,,\notag\\
\nabla\Psi&=d\Psi+\frac{1}{2}W^{A}\gamma_A\Psi+\frac{\varepsilon_{+}}{2}E^{A}\gamma_A\Psi\,. \label{MBdefinitions}
\end{align}
Wedge products between differential forms are understood. The coupling constants satisfy
\begin{align}
\mu_{0}&=p\mu_{1}+q\mu_{3}\,, &
\mu_{3}&=p \mu_{2}+q \mu_{1}\,.
\end{align}
The non-degeneracy of the invariant bilinear trace \eqref{IT1} ensures that the dynamics is given by the vanishing of the supercurvature 2-forms, which leads to the following field equations:

\begin{align}
    R^A &= -\frac{p}{2}\epsilon^{ABC}E_{B}E_{C}
-\frac{\varepsilon_{-}}{2}\bar{\Psi}\gamma^A\Psi\,, \notag\\
T^A &= -\frac{q}{2}\epsilon^{ABC}E_{B}E_{C}
-\frac{1}{2}\bar{\Psi}\gamma^A\Psi\,, \label{EOM1}
\end{align}
together with the vanishing of the fermionic curvature $\nabla\Psi=0$.
Note that, in the purely bosonic limit, 
for $q=0$, one obtains a vanishing torsion gravity model which coincides with the AdS CS model for $p=1/\ell^{2}=-\Lambda$, where $\ell$ is related to the cosmological constant $\Lambda$ and corresponds to the AdS radius. 
The cosmological constant appears as a source of torsion for $p=0$. 
In particular, imposing also $q=-2/\ell$ reproduces the teleparallel gravity field equations \cite{Blagojevic:2003vn,Cacciatori:2005wz, Giacomini:2006dr,Geiller:2020edh,Caroca:2021njq}. 
Finally, the trivial case $p=0$ and $q=0$ reproduces the Poincaré field-theoretic configuration.
An analogous reasoning may be applied to the supersymmetric MB theory \eqref{N=1SMB}, where the parameters $p$ and $q$ determine the on-shell supercurvature and supertorsion, respectively, including the corresponding fermionic contributions.

\section{Minimal Carrollian Mielke-Baekler supergravity}\label{sec3}

In this section, we construct the minimal supersymmetric extension of the Carrollian MB gravity theory introduced in \cite{Concha:2025vhd}. 
To obtain a consistent UR CS supergravity theory, we start from the relativistic $\mathcal{N}=1$ MB superalgebra reviewed in Section \eqref{sec2}.
By performing an IW contraction, together with an appropriate rescaling of the coupling constant, we obtain the Carrollian MB superalgebra and its non-degenerate invariant tensor.
These ingredients allows us to construct the corresponding $\mathcal{N}=1$ Carrollian MB supergravity CS action. 

\subsection{Carrollian Mielke-Baekler superalgebra}

The Carrollian limit of the relativistic $\mathcal{N}=1$ MB superalgebra \eqref{N1MB} can be applied through an IW contraction, following the lines of \cite{Concha:2023ejs, Concha:2025vhd,Barriga:2026awj} (see also the approach of \cite{Ravera:2019ize,Ali:2019jjp}).To this end, we start by decomposing the Lorentz index as $A=(0,a)$ with $a=1,2$, distinguishing temporal and spatial components. 
This operation naturally leads to the following splitting of the relativistic generators:
\begin{align}
J_A&\rightarrow \{J_0 \equiv J,J_a\}\,, & P_A&\rightarrow \{P_0 \equiv H,P_a\}\,.
\end{align}
The UR contraction is then implemented by rescaling the temporal translation, spatial Lorentz generators and supercharges, together with the parameter $q$, while leaving $J$ and $P_{a}$ unchanged:
\begin{align}
 H &\rightarrow \sigma H\,, &   J_{a} &\rightarrow \sigma K_{a}\,, \notag \\  Q_{\alpha} &\rightarrow \sqrt{\sigma}\ Q_{\alpha}\,, & q&\rightarrow \frac{1}{\sigma}q\,. 
\end{align}
Here, the contraction parameter $\sigma$ is related to the speed of light $c$ through $\sigma = 1/c$. Then, the limit $\sigma \to \infty$ corresponds to performing the UR limit $c \to 0$. 
On one hand, the rescaling of $q$ avoids infinities in the Carrollian regime and allows the presence of a non-vanishing supertorsion in the limit. On the other hand, the fermionic rescaling ensures a finite and non-trivial supersymmetry anticommutator. Indeed, applying this contraction to the relativistic MB superalgebra \eqref{N1MB}, we obtain the following (anti)commutation relations:
\begin{align}
\left[J,K_{a}\right]&=\epsilon_{ab} K^{b}\,,&
\left[J,P_{a}\right]&=\epsilon_{ab} P^{b}\,,\notag\\
\left[K_{a},P_{b}\right]&=-\epsilon_{ab}H\,,&
\left[P_{a},P_{b}\right]&=-\epsilon_{ab} \left(pJ+qH\right)\,,\notag\ \\
\left[H,P_{a}  \right]&=p\epsilon_{ab}K^{b} \,, & 
\left[J,Q_{\alpha}\right]&=-\frac{1}{2}(\gamma_0){^{\ \beta}_{\alpha}}Q_\beta\,, \notag \\
\left[P_{a},Q_{\alpha}\right]&=-\frac{\sqrt{p}}{2}(\gamma_a){^{\ \beta}_{\alpha}}Q_\beta\,,\notag\\
\{Q_{\alpha},Q_{\beta}\}&=-\left(\gamma^{0}C\right)_{\alpha\beta}H -\sqrt{p}\left(\gamma^{a}C\right)_{\alpha\beta}K_a\,. \label{sMBUR1}
\end{align}
This superalgebra corresponds to the minimal supersymmetric extension of the C-MB algebra introduced in \cite{Concha:2025vhd}.
An interesting feature of the Carrollian MB superalgebra is that the anticommutator of two supercharges closes on the temporal generator $H$ and Carroll boost generators $K_{a}$. This contrast with the NR $\mathcal{N}=1$ MB superalgebra studied in \cite{Barriga:2026awj}, where the presence of $H$ in the anticommutator of two supercharges requires to start from a relativistic $\mathcal{N}=2$ superalgebra and performing an algebraic expansion.
In the UR regime, instead, a direct IW contraction of the minimal relativistic superalgebra already provides the desired supersymmetric structure, in agreement with the 
consistency requirement
of relativistic supersymmetry algebras
that the supercharges close on the temporal translation generators.
This observation allows us to regard our UR $\mathcal{N}=1$ MB superalgebra as a good candidate to construct the minimal consistent supersymmetric extension of the UR MB gravity theory of \cite{Concha:2025vhd}, without requiring additional generators.

The invariant bilinear form of the Carrollian MB superalgebra \eqref{sMBUR1} is obtained by implemented the rescaling of the coupling constant $\mu_1\rightarrow\sigma\tilde{\mu_{1}}$ in the relativistic invariant tensor \eqref{IT1}, followed by the UR limit $\sigma\rightarrow\infty$. Its non-vanishing components are given by
\begin{align}
\langle JJ\rangle&=-\tilde{\mu}_{2}\,, \notag\\
\langle K_{a} P_{b} \rangle &= \tilde{\mu}_{1} \delta_{ab}\,,\notag\\
\langle JH\rangle&=-\tilde{\mu}_{1}\,,\notag\\
\langle P_{a}P_{b}\rangle&=(p\tilde{\mu}_{2}+q\tilde{\mu}_{1})\delta_{ab}\,,\notag\\
\langle Q_{\alpha}  Q_{\beta} \rangle&=2\tilde{\mu}_{1}C_{\alpha\beta}\,. \label{IT2}
\end{align}
Importantly, the UR limit preserves the non-degeneracy of the invariant tensor provided that $\tilde{\mu}_{1}\neq 0$, without the need to introduce additional auxiliary generators (and the corresponding
gauge fields). 
This property is essential for obtaining a well-defined Carrollian CS supergravity formulation directly from the minimal supersymmetric extension of the MB algebra. 
In particular, the non-degeneracy of the invariant tensor ensures the presence of a kinetic term for each gauge field and that the field equations are given by the vanishing of the corresponding supercurvature two-forms.

\subsection{Chern-Simons supergravity action}

We now turn to the construction of the CS supergravity action associated with the minimal Carrollian MB superalgebra \eqref{sMBUR1}. To this end, let us consider the gauge connection one-form, 
\begin{equation}
A= \omega J + \omega^{a}K_{a} + \tau H + e^{a}P_{a} + \bar{\psi} \, Q \,. \label{NRoneform} 
\end{equation}
The corresponding supercurvature two-form, $F=dA+\frac{1}{2}\left[A,A\right]$, reads
\begin{align}
F &= R(\omega ){J}
+R^{a}(\omega ^{b}){K}_{a}+R(\tau ){H}+R^{a}(e^{b}){P}_{a} + \nabla \bar{\psi} \, Q \,.\label{supertorcuv}
\end{align}
The components along the bosonic generators are given by
\begin{align}
R(\omega) &= d \omega + \frac{p}{2}\epsilon^{ab}e_{a}e_{b} \,, \notag  \\
R^{a}(\omega ^{b}) &= d\omega ^{a}+ p\epsilon^{ab}\tau e_{b} + \epsilon^{ab}\omega \omega_{b} +\frac{\sqrt{p}}{2}{\bar{\psi} \gamma^{a}\psi} \,, \notag \\
R(\tau ) &= d \tau +\epsilon^{ab}e_{a}\omega_{b}+\frac{q}{2}\epsilon^{ab}e_{a}e_{b}+\frac{1}{2}{\bar{\psi}\gamma^{0}\psi} \,, \notag \\
R^{a}(e^{b}) &= de^{a}+\epsilon ^{ab}\omega e_{b} \,, \label{N2curvNRone}
\end{align}
while the fermionic component reads
\begin{align}
\nabla \psi &= d\psi +\frac{\sqrt{p}}{2}e^{a} {\gamma_{a}}\psi + \frac{1}{2}\omega {\gamma_{0}}\psi \,.  \label{N2curvNRtwo}
\end{align}
Using the gauge connection one-form \eqref{NRoneform} and the invariant bilinear form \eqref{IT2}, we finally obtain the minimal super-Carrollian MB theory in the CS formulation:
\begin{align}
I_{\mathrm{sC-MB}} = \int \Big[&
{\tilde{\mu}_{0}\,\epsilon_{ac}\,\tau\,e^{a}e^{c}}
+2\tilde{\mu}_{1}\left(e^{a}\,\widetilde{R}_{a}(\omega^{b})-\tau\,\widetilde{R}(\omega)\right)
-\tilde{\mu}_{2}\,\omega\,\widetilde{R}(\omega)
+\tilde{\mu}_{3}\,e^{a}R_{a}(e^{b})\notag \\   
& -2\tilde{\mu}_{1}\left( \bar{\psi} d\psi +\frac{\sqrt{p}}{2}\bar{\psi}e^{a} {\gamma_{a}}\psi +\frac{1}{2} \bar{\psi}\omega{\gamma_{0}}\psi \right)\Big]\,, \label{N1sCMBact}
\end{align}
with
\begin{align}
\widetilde{R}(\omega)&=d \omega\,,
&
\widetilde{R}^{a}(\omega^{b})&=d \omega^{a}+\epsilon^{ac}\,\omega\,\omega_{c}\,. \label{tildecurv}
\end{align}
Here, $\tilde{R}\left(\omega\right)$ and $\tilde{R}^{a}\left(\omega^{b}\right)$ denote the standard gauge curvature two-forms of Carroll gravity \cite{Bergshoeff:2014jla,Hartong:2015xda,Figueroa-OFarrill:2022mcy}, associated with spatial rotations and Carroll boosts, respectively.
The coupling constants satisfy $\tilde{\mu}_{0}=p\tilde{\mu}_{1}$ and $\tilde{\mu}_{3}=p\tilde{\mu}_{2}+q\tilde{\mu}_{1}$. 
Thus, although the invariant bilinear form involves only two independent constants, the Lagrangian \eqref{N1sCMBact} contains the Carrollian sector of the four terms appearing in the relativistic MB supergravity action \eqref{N=1SMB}, namely the cosmological, the Einstein-Hilbert, the exotic Lorentz CS, and the torsional term. 
Interestingly, unlike its relativistic version, the fermionic contribution appears only in the sector proportional to $\tilde{\mu}_{1}$, while the $\tilde{\mu}_{2}$ sector provide an additional purely bosonic supersymmetric invariant. 
Although the latter is not required for the minimal supersymmetric formulation, it contributes to the general CS action through the exotic and torsional terms, enriching the invariant structure of the theory.

The resulting model, which we denote as C-MB supergravity, constitutes the minimal supersymmetric extension of the C-MB gravity theory developed in \cite{Concha:2025vhd}. Alternatively, the CS action \eqref{N1sCMBact} can also be obtained directly by applying the UR limit of the relativistic MB supergravity action \eqref{N=1SMB}. To this end, we consider the following rescaling of the relativistic MB coupling constants:
\begin{align}
\mu_{0}&\rightarrow \sigma\,\tilde{\mu}_{0}\,,
&
\mu_{1}&\rightarrow \sigma\,\tilde{\mu}_{1}\,,
&
\mu_{2}&\rightarrow \tilde{\mu}_{2}\,,
&
\mu_{3}&\rightarrow \tilde{\mu}_{3}\,, 
\end{align}
together with the rescaling $q \to \frac{1}{\sigma}q$, and the following redefinitions of the relativistic gauge fields:
\begin{align}
W^{0}&\rightarrow \omega\,,
&
E^{a}&\rightarrow e^{a}\,,
&
E^{0}&\rightarrow \sigma^{-1}\tau\,,
&
W^{a}&\rightarrow \sigma^{-1}\omega^{a},
& \psi &\rightarrow \sigma^{-1/2}\psi\,.
\end{align}
Considering the limit $\sigma\to\infty$, we recover the Carrollian CS supergravity action \eqref{N1sCMBact}.
Although this procedure establishes a direct relation between the relativistic and Carrollian supergravity actions, it does not manifest the underlying symmetry algebra obtained through the algebraic contraction process. 

\subsection{Field equations and geometric implications}

We now discuss the field equations of the minimal Carrollian MB supergravity theory, focusing on the geometric implications of the parameters $p$ and $q$ for the Carrollian supercurvature and supertorsion.

Provided that the invariant bilinear form is non-degenerate, the CS equations of motion are equivalent to the vanishing of the complete MB supercurvature two-form, $F=0$.
Using the curvature components \eqref{N2curvNRone}-\eqref{N2curvNRtwo}, and the definitions \eqref{tildecurv}, these equations can be written as follows:
\begin{equation}
\begin{aligned}
    \tilde{R}(\omega)&=-\frac{p}{2}\epsilon^{ab}e_{a}e_{b}\,,\\
    \tilde{R}^{a}(\omega^{b})&=-p\,\epsilon^{ab}\tau e_{b}-\frac{\sqrt{p}}{2}\,\bar{\psi}\gamma^{a}\psi\,,\\
    T_{\rm C}&=-\frac{q}{2}\,\epsilon^{ab}e_{a}e_{b}-\frac{1}{2}\bar{\psi}\gamma^{0}\psi\,,\\
    R^{a}(e^{b})&=0\,,\\
    \nabla\psi&=0\,, \label{eom2}
\end{aligned}
\end{equation}
where the bosonic temporal Carrollian torsion two-form
\cite{Bergshoeff:2014jla,Ravera:2019ize,Concha:2025vhd} is defined as
\begin{equation}
T_{\rm C}
:=
d\tau+\epsilon^{ab}e_a\omega_b\,.
\label{sCMBtemporalTorsion}
\end{equation}
Thus, the field equation for the temporal supertorsion can be equivalently express as 
\begin{align}
    \widehat{T}_{\rm C}:=T_{\rm C}+\frac{1}{2}\bar{\psi}\gamma^{0}\psi=-\frac{q}{2}\epsilon^{ab}e_{a}e_{b}\,. \label{scarTorsion}
\end{align}
In contrast to the standard Carrollian supergravity case, where the temporal supertorsion vanishes on-shell, the MB deformation allows for a non-vanishing supertorsion proportional to the $q$ parameter.
In the bosonic limit, one recovers the corresponding temporal-torsion equation of the C-MB gravity model introduced in \cite{Concha:2025vhd}.
Notice that, for $q=0$, the standard vanishing supertorsion constraint is recovered, although the bosonic temporal torsion may still receive contributions from the gravitino bilinear.
Whether the fermionic contribution to the bosonic temporal torsion admits a direct interpretation in terms of the null-hypersurface quantities identified in the bosonic C-MB theory \cite{Concha:2025vhd} remains an open question, requiring a separate supersymmetric
geometric analysis.




The fermionic field equation is determined by the covariant derivative of the gravitino, whose structure follows directly from the commutation relations of the Carrollian MB superalgebra \eqref{sMBUR1}. In particular, the MB parameter $p$ enters through the coupling proportional to $\sqrt{p}$, while $q$ does not appear explicitly in their fermionic covariant derivative. Furthermore, the absence of the Carroll boost connection $\omega^{a}$ follows from the vanishing commutator between the boost generators and the supercharges.

In the purely bosonic case, the field equations reduce to those of the C-MB gravity \cite{Concha:2025vhd}, recovering its geometric interpretation in terms of null hypersurfaces.
In particular, the temporal Carrollian torsion is related to the non-affinity of the null generators, with the parameter $q$ controlling the corresponding torsional contribution. Extending this geometric interpretation to the supersymmetric theory, including the possible role of fermionic contributions, remains an interesting direction to explore.

The MB parameters $p$ and $q$ allow us to recover different Carrollian supergravity models as particular cases of the C-MB supergravity theory. These limits are realized not only at the level of the underlying $\mathcal{N}=1$ MB superalgebra \eqref{sMBUR1}, but also in the corresponding CS action \eqref{N1sCMBact} and field equations \eqref{eom2}. The resulting supersymmetric models, together with their on-shell geometric properties, are summarized in Table \ref{tab:pq}.

\begin{table}[H]
\centering
\caption{Carrollian CS supergravity theories within the
supersymmetric C-MB framework.}
\vspace{2mm}
\label{tab:pq}
\renewcommand{\arraystretch}{1.25}
\begin{tabular}{p{0.33\textwidth}ccp{0.35\textwidth}}
\hline
Carrollian-type supergravity & $p$ & $q$ & On-shell geometry \\
\hline
UR torsional supergravity
& $0$ & $-2/\ell$
& Vanishing spatial rotation and boost curvatures;
non-vanishing temporal supertorsion \\

AdS-Carroll supergravity
& $1/\ell^2$ & $0$
& Spatial rotation and boost curvatures controlled by $1/\ell^{2}$;
vanishing temporal supertorsion \\

Carroll supergravity
& $0$ & $0$
& Vanishing spatial rotation and boost curvatures;
vanishing temporal supertorsion \\
\hline
\end{tabular}
\end{table}
These particular cases illustrate the unifying character of the C-MB supergravity construction, where the parameters $p$ and $q$ govern the spatial rotation and Carroll boost curvatures and the temporal supertorsion, respectively, while admitting a non-degenerate invariant bilinear form.





\section{Extended Carrollian Mielke-Baekler supergravity}\label{sec4}

In this section, we extend the previous construction to the $\mathcal{N}=2$ case.
Beyond the presence of two supercharges, the extended theory involves additional internal generators, which contribute to the supercurvatures and the corresponding CS theory. For particular choices of the MB parameters $p$ and $q$, the construction recovers the AdS-Carroll superalgebra and its flat limit discussed in \cite{Ali:2019jjp} up to conventions on the generators, while the MB deformation allows for non-vanishing temporal supertorsion, as in the minimal case. To obtain this extension, we start from the $\mathfrak{so}(2)$-extended relativistic MB superalgebra \cite{Barriga:2026awj}, with the internal sector constrained by the Jacobi identities, and perform an UR contraction, together with the corresponding contraction of its invariant bilinear form.

\subsection{\texorpdfstring{$\mathcal{N}=2$}{N2} Carrollian superalgebra}

Let us start with the $\mathfrak{so}(2)$-extended $\mathcal{N}=2$ MB superalgebra in the basis used here. Besides the Lorentz and translation generators $J_{A}$ and $P_{A}$, the algebra is spanned by two Majorana supercharges $Q^{i}_{\alpha}$, with $i=1,2$, together with the additional bosonic generators $T$ and $U$. We adopt the internal convention $\epsilon^{12}=+1$, independently of the Lorentz Levi-Civita tensor. We restrict the real Carrollian construction to $p\geq0$ and $q\in\mathbb R$. The non-vanishing (anti)-commutation relations in the relativistic basis used here are given by:
\begin{align}
\left[J_{A},J_{B}\right]&=\epsilon_{ABC} J^{C}\,,\notag\\
\left[J_{A},P_{B}\right]&=\epsilon_{ABC} P^{C}\,, \notag\\
\left[P_{A},P_{B}\right]&=\epsilon_{ABC} \left(pJ^{C}+qP^{C}\right)\,, \notag\\
\left[J_{A},Q_{\alpha}^{i}\right]&=-\frac{1}{2}(\gamma_A)_{\alpha}^{\ \beta}Q_\beta^{i}\,,\notag\\
\left[P_{A},Q_{\alpha}^{i}\right]&=-\frac{\varepsilon_{+}}{2}(\gamma_A)_{\alpha}^{\ \beta}Q_\beta^{i}\,,\notag\\
[T,Q^i_\alpha]&=-\frac12\epsilon^{ij}Q^j_\alpha\,,\notag\\
[U,Q^i_\alpha]&=-\frac q4\epsilon^{ij}Q^j_\alpha\,,\notag\\
\{Q^i_\alpha,Q^j_\beta\}&=-\delta^{ij}(\gamma^AC)_{\alpha\beta}(\varepsilon_-J_A+P_A)
-2C_{\alpha\beta}\epsilon^{ij}(U+\varepsilon_-T)\,,\label{N2MB}
\end{align}
where $Q^{i}_\alpha$ are Majorana spinor (fermionic) charges, and the constants $\varepsilon_{\pm}$ are defined in \eqref{rmasmen}. Interestingly, the MB parameter $q$ plays a twofold role. Besides controlling the torsional deformation of the gravitational sector, it determines the action of the internal generator $U$ on the supercharges. In the MB basis, $U$ contributes to the $R$-symmetry transformations for $q\ne0$, whereas it becomes central for $q=0$. We observe that, analogously to the $\mathcal{N}=2$ super AdS case \cite{Howe:1995zm}, the presence of the bosonic generator $U$ and the $\mathfrak{so}\left(2\right)$ automorphism generator $T$ is required to ensure the non-degeneracy of the associated invariant bilinear trace in the Poincaré limit $\left(p,q,\varepsilon_\pm\right)\rightarrow 0$. 
The non-vanishing components of the invariant tensor associated with the superalgebra \eqref{N2MB} read
\begin{align}
\langle J_{A}J_{B} \rangle &= \mu_{2} \eta_{AB}\,, &  \langle TT \rangle&= \mu_{2}\,, \notag \\
\langle J_{A}P_{B} \rangle &= \mu_{1} \eta_{AB}\,, 
& \langle TU \rangle &=\frac{1}{2}\left(\mu_{1}-\varepsilon_{-}\mu_{2}\right)\,, \notag \\
\langle P_{A}P_{B} \rangle &= \left(p\mu_{2}+q\mu_{1}\right) \eta_{AB}\,,  & \langle UU \rangle&=\frac{1}{4}\Bigl[\left(q-2\varepsilon_{-}\right)\mu_{1} + \varepsilon_{-}\left( \varepsilon_{-}+\varepsilon_{+} \right) \mu_{2}\Bigr]\,, \notag \\
\langle Q^{i}_{\alpha}Q^{j}_{\beta}\rangle &= 2\left(\varepsilon_{-}\mu_2+\mu_1\right)C_{\alpha\beta}\delta^{ij}\,. \label{IT3}
\end{align}
The invariant tensor \eqref{IT3} is non-degenerate provided that $(\mu_1+\varepsilon_-\mu_2)(\mu_1-\varepsilon_+\mu_2)\ne0$. Following the procedure introduced in Section \ref{sec3}, we decompose the Lorentz index $A$ into temporal and spatial components,
$A\rightarrow(0,a)$, with $a=1,2$.
Accordingly, the relativistic generators split as
$J_A\rightarrow \{J_0=: J,J_a\}$ and $\{P_0=: H,P_a\}$.
In addition, we introduce the following combination of the  fermionic generators: 
\begin{equation}
    Q_\alpha^{\pm}:=\frac{1}{\sqrt{2}}\left(Q_\alpha^1\pm (\gamma_0)_{\alpha}^{\ \beta}Q_\beta^2 \right)\,,
\end{equation}
such that the $\mathcal{N}=2$ MB superalgebra takes a form better suited for taking the UR limit (see also \cite{Ravera:2022buz} for a similar reasoning). In this basis, the UR limit of the $\mathcal{N}=2$ MB superalgebra \eqref{N2MB} can be implemented through the following rescaling of the generators: 
\begin{align}
 H &\to \sigma H\,, & J_{a} &\to \sigma K_{a}\,, & U &\to \sigma U\,, & Q^{\pm}&\to \sqrt{\sigma}Q^{\pm}\,, & q&\to \frac{1}{\sigma}q\,. \label{rescal}
\end{align}
Taking the limit $\sigma \to \infty$, for which $\varepsilon_\pm\to\sqrt{p}$, we obtain the following non-vanishing (anti)commutators:
\begin{align}
\left[J,K_{a}\right]&=\epsilon_{ab} K_{b}\,,&   \left[J,P_{a}\right]&=\epsilon_{ab} P_{b}\,,\notag\\
\left[H,P_{a}\right]&=p\epsilon_{ab} K^b\,, \notag & \left[K_{a},P_{b}\right]&=-\epsilon_{ab} H\,,\notag\\
\left[J,Q_{\alpha}^{\pm}\right]&=-\frac{1}{2}(\gamma_0)_{\alpha}^{\,\beta}Q_\beta^{\pm}\,, &\left[P_{a},P_{b}\right]&=-\epsilon_{ab} \left(pJ+qH\right)\,,\notag \\
\left[P_a,Q_{\alpha}^{\pm}\right]&=-\frac{\sqrt{p}}{2}(\gamma_a)_{\alpha}^{\ \beta}Q_\beta^{\mp}\,, \notag &\left[T,Q_{\alpha}^{\pm}\right]&=\pm\frac{1}{2}(\gamma_0)_{\alpha}^{\ \beta}Q_\beta^{\pm}\,,\notag\\
\{Q_{\alpha}^{-},Q_{\beta}^{-}\}&=-\left(\gamma^{0}C\right)_{\alpha\beta}\left[H-2U\right]\,,\notag \\
\{Q_{\alpha}^{+},Q_{\beta}^{+}\}&=-\left(\gamma^{0}C\right)_{\alpha\beta}\left[H+2U\right]\,,\notag \\
\{Q_{\alpha}^{+},Q_{\beta}^{-}\}&=-\sqrt{p}\left(\gamma^{a}C\right)_{\alpha\beta}K_a\,. \label{N2sCMBalg}
\end{align}
An interesting feature of the $\mathcal{N}=2$ Carrollian MB superalgebra \eqref{N2sCMBalg} is the presence of the additional generators $T$ and $U$. In particular, $T$ generates the internal $\mathfrak{so}(2)$ symmetry, while $U$ is a central charge appearing in the supersymmetry anticommutator. Remarkably, the UR contraction restores the central nature of $U$ in the MB basis even for non-vanishing $q$, despite the persistence of the torsional deformation in the gravitational sector. On the other hand, the mixed anticommutator closes on the Carroll boost generators with a coefficient proportional to $\sqrt{p}$. Unlike its NR counterpart, the present Carrollian superalgebra can be obtained directly through an IW contraction of the relativistic $\mathcal{N}=2$ MB superalgebra \eqref{N2MB}. In contrast, the construction of the NR MB supergravity theory presented in \cite{Barriga:2026awj} requires an algebra expansion to obtain a consistent supersymmetric structure admitting a non-degenerate invariant bilinear form. Nevertheless, more general Carrollian extensions could also be explored through algebra expansions, following the approach developed in \cite{Concha:2024dap} for non-Lorentzian $\mathcal{N}=2$ superalgebras starting from the AdS superalgebra and its flat limit. Such extensions lie beyond the scope of the present work.

As in the minimal case, particular choices of the MB parameters $p$ and $q$ reproduce known Carrollian superalgebras. In particular, fixing $p=1/\ell^{2}$ and $q=0$ yields the $(2,0)$ AdS-Carroll algebra, up to conventions on the generators \cite{Ali:2019jjp}. On the other hand, $p=q=0$ yields its flat counterpart, the $\mathcal{N}=2$ Carroll superalgebra, with the same normalization of $U$ as in \eqref{N2sCMBalg}. Finally, setting $p=0$ and $q=-2/\ell$ yields a torsional $\mathcal{N}=2$ Carrollian superalgebra, corresponding to the Carrollian teleparallel branch of the super MB construction discussed in \cite{Caroca:2021njq}. Notice that, in the contracted superalgebra \eqref{N2sCMBalg}, the MB parameter $q$ enters the bosonic commutation relations but does not appear explicitly in those involving the supercharges. However, as in the minimal case, it modifies the temporal supertorsion constraint of the corresponding CS supergravity theory, as we shall see in the next subsection.

One can show that the invariant bilinear form of the $\mathcal{N}=2$ Carrollian MB superalgebra has the following non-vanishing components:
\begin{align}
\langle JJ\rangle&=-\tilde{\mu}_{2}\,, &\quad \langle TT \rangle&=\tilde{\mu}_{2}\,, \notag \\
\langle K_{a} P_{b} \rangle &= \tilde{\mu}_{1} \delta_{ab}\,, &\quad \langle TU\rangle&=\frac{1}{2}\tilde{\mu}_{1}\,, \notag \\
\langle JH\rangle &= -\tilde{\mu}_1\,,
&
\langle Q^+_\alpha Q^+_\beta\rangle
&= 2\tilde{\mu}_1 C_{\alpha\beta}\,,
\notag\\
\langle P_a P_b\rangle
&= (p\tilde{\mu}_2+q\tilde{\mu}_1)\delta_{ab}\,,
&
\langle Q^-_\alpha Q^-_\beta\rangle
&= 2\tilde{\mu}_1 C_{\alpha\beta}\,. \label{N2sCMBinvtens}
\end{align}
The explicit components of the invariant bilinear form can be obtained by taking the UR limit of the relativistic invariant tensor \eqref{IT3}, together with the appropriate rescaling of its coupling constants. Specifically, $\mu_1\to\sigma\widetilde{\mu}_1$ and $\mu_2\to\widetilde{\mu}_2$, together with \eqref{rescal}, give \eqref{N2sCMBinvtens}. In particular, the non-vanishing pairing $\langle T U\rangle = \frac{1}{2}\tilde{\mu}_{1}$, together with the gravitational and fermionic components of the invariant tensor, ensures its non-degeneracy for $\tilde{\mu}_{1}\neq 0$. For $p=1/\ell^2$ and $q=0$, the invariant form reproduces the AdS-Carroll invariant form of Ref.~\cite{Concha:2024dap}, upon identifying the generator $U$ of that reference with $2U$ in our normalization, while keeping the normalization of $T$ unchanged.
Thus, the UR contraction provides the necessary ingredients to construct a well-defined $\mathcal{N}=2$ Carrollian MB supergravity theory without requiring further generators. We now turn to the construction of the corresponding CS action.

\subsection{Extended Chern-Simons supergravity action}

The gauge connection one-form associated with the $\mathcal{N}=2$ Carrollian MB superalgebra \eqref{N2sCMBalg} reads
\begin{equation}
A= \omega J + \omega^{a}K_{a} + \tau H + e^{a}P_{a} + t \, T + u \, U+\bar{\psi}^{+} Q^{+}+ \bar{\psi}^{-} Q^{-} \,,
\label{N=2URoneform}
\end{equation}
where $t$ and $u$ are the gauge fields associated with the additional generators $T$ and $U$, respectively, while $\psi^{\pm}$ denote two Majorana gravitini. 
The corresponding supercurvature two-form is given by
\begin{eqnarray}
F &=&R(\omega ){J}
+R^{a}(\omega ^{b}){K}_{a}+R(\tau ){H}+R^{a}(e^{b}){P}_{a}\notag\\ &&+R(t)T+R(u)U+ \nabla \bar\psi^{+} Q^{+}+\nabla \bar\psi^{-} Q^{-}\,, \label{N=2supertorcuv}
\end{eqnarray}
where the components along the bosonic generators are 
\begin{align}
R(\omega) &:= d \omega + \frac{p}{2}\epsilon^{ab}e_{a}e_{b} \,, \notag \\
R^{a}(\omega ^{b}) &:=d\omega ^{a}+ p\epsilon^{ab}\tau e_{b} + \epsilon^{ab}\omega \omega_{b} +\sqrt{p}\bar{\psi}^{+} \gamma^{a}\psi^{-} \,, \notag\\
R(\tau ) &:= d \tau +\epsilon^{ab}e_{a}\omega_{b}+\frac{q}{2}\epsilon^{ab}e_{a}e_{b}+\frac{1}{2}\bar{\psi}^{+}\gamma^{0}\psi^{+}+\frac{1}{2}\bar{\psi}^{-}\gamma^{0}\psi^{-} \,, \notag\\
R^{a}(e^{b}) &:= de^{a}+\epsilon ^{ab}\omega e_{b} \,, \notag \\
R(t)&:= dt\,, \notag \\
R(u)&:= du+\bar{\psi}^{+}\gamma^{0}\psi^{+}-\bar{\psi}^{-}\gamma^{0}\psi^{-}\,, \label{N2curvURone}
\end{align}
while the fermionic components read
\begin{align}
\nabla \psi^{+} &:= d\psi^{+} +\frac{\sqrt{p}}{2}e^{a}\gamma_{a}\psi^{-} + \frac{1}{2}\omega\gamma_{0}\psi^{+}-\frac{1}{2}t\gamma_{0}\psi^{+} \,,\notag\\
\nabla \psi^{-} &:= d\psi^{-} +\frac{\sqrt{p}}{2}e^{a}\gamma_{a}\psi^{+} + \frac{1}{2}\omega\gamma_{0}\psi^{-} + \frac{1}{2}t\gamma_{0}\psi^{-}\,.\label{N2curvURtwo}
\end{align}

Using the gauge connection one-form \eqref{N=2URoneform} together with the invariant tensor \eqref{N2sCMBinvtens}, we obtain the $\mathcal{N}=2$ Carrollian CS MB action, up to boundary terms 
\begin{align}
I^{\mathcal{N}=2}_{\mathrm{sC-MB}}
=\int\Big\{&
\widetilde{\mu}_0\epsilon_{ac}\tau e^a e^c
\nonumber\\
&+2\widetilde{\mu}_1\Big[
e^a\widetilde R_a(\omega^b)
-\tau\widetilde R(\omega)
+\frac{1}{2}t\,du
-\bar{\psi}^+\nabla\psi^+
-\bar{\psi}^-\nabla\psi^-
\Big]
\nonumber\\
&-\widetilde{\mu}_2\Big[
\omega\widetilde R(\omega)-t\,dt
\Big]
+\widetilde{\mu}_3 e^a R_a(e^b)
\Big\}\,,
\label{eq:N2-CS-action}
\end{align}
with $\tilde{R}(\omega)$ and $\tilde{R}_{a}(\omega^{b})$ given by \eqref{tildecurv}. As in the minimal case, the coupling constants satisfy $\tilde{\mu}_{0}=p\tilde{\mu}_{1}$ and $\tilde{\mu}_{3}=p\tilde{\mu}_{2}+q\tilde{\mu}_{1}$. Let us note that the action \eqref{eq:N2-CS-action} preserves the Carrollian MB gravitational terms appearing in the minimal case, while the extended supersymmetric sector introduces the gauge fields $t$ and $u$, together with the two Majorana spinor fields $\psi^{\pm}$.  In particular, the internal sector contributes through the CS terms $tdt$ and $tdu$, whereas the fermionic contributions remain in the sector proportional to $\tilde{\mu}_{1}$.  The gravitini are also coupled through the terms proportional to $\sqrt{p}$, while the internal gauge field $t$ contributes to their covariant derivatives with opposite signs.

Since the invariant tensor \eqref{N2sCMBinvtens} is non-degenerate for $\widetilde{\mu}_1\ne0$, the field equations of the theory imply the vanishing of the complete supercurvature two-form, $F=0$. Here we assume the boundary to be trivial, and we do not focus on the boundary analysis, which is left for future developments. As in the minimal theory, the parameter $q$ determines the temporal supertorsion, now including the contributions from both gravitini. In particular,he components of $F=0$ along $H$ and $U$ give 
\begin{align}
T_{\rm C}
&=
-\frac{q}{2}\epsilon^{ab}e_a e_b
-\frac{1}{2}\left(\bar{\psi}^{+}\gamma^{0}\psi^{+}
+\bar{\psi}^{-}\gamma^{0}\psi^{-}\right)\,,\notag\\
du
&=
\bar{\psi}^{-}\gamma^{0}\psi^{-}-\bar{\psi}^{+}\gamma^{0}\psi^{+}\,,
\end{align}
where $T_{C}$ corresponds to the bosonic temporal Carrollian torsion defined in \eqref{sCMBtemporalTorsion}. Here, we have that the two gravitino bilinears appear in the temporal supertorsion equation, while their relative difference determines the curvature associated with $U$. The sum of the two diagonal gravitino bilinears enters the bosonic temporal torsion equation, while their difference determines $du$. In addition, the components of $F=0$ along the spatial rotation and Carroll boost generators give
\begin{align}
    \tilde{R}\left(\omega\right)&=-\frac{p}{2}\epsilon^{ab}e_{a}e_{b}\,,\notag\\
    \tilde{R}^{a}\left(\omega^{b}\right)&=-p\epsilon^{ab}\tau e_{b}-\sqrt{p}\bar{\psi}^{+}\gamma^{a}\psi^{-}\,.
\end{align}
The remaining components of the vanishing supercurvature condition are
\begin{align}
    dt&=0\,,& R^a(e^b)&=0\,, &\nabla\psi^+&=0\,,&\nabla\psi^-&=0\,. \notag
\end{align}

Analogously to the minimal case, the parameter $p$ controls both curvature sectors, which vanish on-shell for $p=0$.

Finally, the particular choices of the MB parameters $p$ and $q$ lead to different geometric branches of Carrollian CS supergravity. Indeed, setting $p=1/\ell^{2}$ and $q=0$ yields an extended AdS-Carroll supergravity of $(2,0)$ type \cite{Ali:2019jjp,Concha:2024dap}, with the invariant form \eqref{N2sCMBinvtens}, while $p=q=0$ yields its flat Carroll counterpart. On the other hand, the particular choice $p=0$ and $q=-2/\ell$ gives rise to a particular $\mathcal{N}=2$ torsional supergravity model, whose bosonic sector corresponds to the teleparallel branch of the C-MB gravity introduced in \cite{Concha:2025vhd}. 


\section{Conclusions}\label{Ccls}

In this work, we have constructed the minimal and extended supersymmetric extensions of three-dimensional Carrollian MB gravity in the CS formulation. 
Starting from the relativistic MB superalgebras, we performed suitable UR contractions and derived the corresponding Carrollian superalgebras admitting non-degenerate invariant bilinear forms. These invariant forms allow us to construct the corresponding CS supergravity actions without resorting to algebra expansions, in contrast to the NR MB supergravity construction of \cite{Barriga:2026awj}, which was obtained through a semigroup expansion of the relativistic $\mathcal{N}=2$ MB superalgebra. The resulting models preserve the gravitational sector of bosonic C-MB gravity \cite{Concha:2025vhd} and are characterized by the parameters $p$ and $q$, which govern the Carrollian rotation and boost curvatures and the temporal supertorsion, respectively. Particular choices of $p$ and $q$ reproduce known AdS-Carroll and flat supergravity theories \cite{Ravera:2019ize,Ali:2019jjp}, together with a torsional branch. These results show that a non-vanishing temporal supertorsion can be consistently incorporated into Carrollian supergravity, providing a framework in which its interplay with supersymmetry can be explicitly studied. 

The CS formulation makes the geometrical role of the fermionic sector particularly transparent. The temporal torsion equation distinguishes the contribution of the MB deformation from that of the gravitini. For $q=0$, the temporal supertorsion vanishes on-shell, although the bosonic temporal torsion can still receive gravitino contributions. Conversely, in the absence of gravitini and for $q\neq0$, one recovers the temporal torsion sourced by the MB deformation in bosonic C-MB gravity \cite{Concha:2025vhd}. In the $\mathcal{N}=2$ theory, the sum of the two diagonal gravitino bilinears enters the temporal torsion equation, while their difference determines $du$.

Several directions deserve further investigation. Since Carrollian geometry naturally arises on null hypersurfaces, it would be interesting to explore the physical implications of non-vanishing temporal supertorsion in the supersymmetric Carrollian setting, particularly at black-hole horizons and null infinity \cite{deBoer:2023fnj,Ecker:2023uwm}. In the bosonic C-MB theory, temporal Carrollian torsion has been related to the non-affinity of null generators \cite{Concha:2025vhd}. A natural question is whether this geometric interpretation can be extended to the supersymmetric theories constructed here, and how the interplay between curvature and torsion, controlled by the MB parameters $p$ and $q$, affects the corresponding null geometries. 
Such an analysis could provide further insights into the physical role of non-vanishing torsion in Carrollian supergravity.
In this context, it would also be interesting to make contact with the fermionic contributions to intrinsic torsion found in two-dimensional $\mathcal{N}=2$ Carroll dilaton supergravity \cite{Grumiller:2024dql}.

A complementary direction concerns the boundary dynamics of these models. 
The CS formulation developed here provides a natural framework for studying consistent boundary conditions, asymptotic symmetries and surface charges. In particular, it would be interesting to determine how the MB parameters and the invariant bilinear form affect the resulting asymptotic symmetry superalgebras and their possible central extensions. 
In this context, the geometric approach to the boundary problem in supergravity \cite{Andrianopoli:2014aqa,Ipinza:2016con,Concha:2018ywv,Andrianopoli:2021rdk}, together with the rheonomic formulation \cite{Castellani:1991eu,Ravera:2018zvm}, could provide complementary tools for analyzing boundary terms and the preservation of supersymmetry.
It would also be worthwhile to explore whether the dual-diffeomorphism structures identified in three-dimensions MB gravity \cite{Geiller:2020edh,Geiller:2020okp} admit a Carrollian supersymmetric counterpart. These questions could help to clarify the role of the MB torsional deformation in the boundary dynamics of Carrollian supergravity and its possible implications for flat holography. 

\section*{Acknowledgments}

This work was funded by the National Agency for Research and Development ANID through FONDECYT grants No. 1231133, 1250642. This work was
supported by the Research project Code DIREG 04/2025 (P.C.) of the Universidad Católica de la Santísima Concepción (UCSC), Chile.  P.C. and E.R. would like to thank to the Dirección de Investigación and Vice-rectoría de Investigación of the Universidad Católica de la Santísima Concepción, Chile, for their constant support.
L.R. is supported by the project GrIFOS, YOUR 2024 MSCA Seal of Excellence
(CUP E13C24003600006, ID SOE2024$\_$0000103).
The Project is supported by the European Union – NextGenerationEU, under the Italian National Recovery and Resilience Plan (NRRP), Mission 4 Component 2 Investment 1.2, funding scheme ``Young Researchers" (D.D. 201, 03.07.2024).
The authors acknowledge the use of AI tools to assist with language editing and improve the clarity of the manuscript.



\appendix

\section{Conventions and spinor identities}
\label{app:conventions}

We work in $2+1$ spacetime dimensions, with Lorentz indices $A,B,C,\ldots =0,1,2$, and spatial Lorentz indices $a,b,c,\ldots =1,2$. The relativistic metric has signature $\eta_{AB}=\mathrm{diag}(-,+,+)$, and we adopt the Levi-Civita convention $\epsilon_{012}=1$, $\epsilon^{012}=-1$.
The following identities hold:
\begin{equation}
\epsilon_{ABC}\epsilon^{ADE}= -\left(
\delta_B{}^D\delta_C{}^E -
\delta_B{}^E\delta_C{}^D
\right)\,,
\end{equation}
and
\begin{equation}
\epsilon_{ABC}\epsilon^{ABD}=
-2\delta_C{}^D \,.
\end{equation}
For spatial indices, we use the symbols $\epsilon_{ab}:=\epsilon_{0ab}$ and $\epsilon^{ab}:=\epsilon^{0ab}$, so that $\epsilon^{ab}=-\delta^{ac}\delta^{bd}\epsilon_{cd}$. The internal antisymmetric symbol $\epsilon^{ij}$ ($i,j=1,2$) is independent of the Lorentz Levi-Civita symbols and is normalized by $\epsilon^{12}=+1$. Throughout the paper, wedge products between differential forms are understood and will be omitted. 

The Dirac gamma matrices satisfy
\begin{equation}
\{\gamma_A,\gamma_B\} = 2\eta_{AB}\,.
\end{equation}
An explicit real representation consistent with our metric convention is given by
\begin{align}
\gamma_0&=i\sigma_y\,,& \gamma_1&=\sigma_x\,,&\gamma_2&=\sigma_z\,,
\end{align}
where $\sigma_i$ denotes the Pauli matrices, with $\gamma^0=-\gamma_0$.

We define the antisymmetrized product of gamma matrices as
\begin{equation}
\gamma_{AB} := \frac12[\gamma_A,\gamma_B]\,,
\end{equation}
which, in our conventions, satisfies
\begin{equation}
\gamma_{AB} = \epsilon_{ABC}\gamma^C\,.
\label{eq:GammaAB-dual}
\end{equation}
The charge conjugation matrix is chosen as
\begin{equation}
C=(C_{\alpha\beta})
=
\begin{pmatrix}
0 & -1\\
1 & 0
\end{pmatrix}\,,
\end{equation}
and satisfies $C^T=-C$ and $(C\gamma_A)^T=C\gamma_A$. Its inverse is $C^{-1}=-C$. For a Majorana spinor $\psi^\alpha$, with spinorial indices $\alpha=1,2$, we adopt the conjugation convention 
\begin{align}
\bar\psi&=\psi^T C,&\bar\psi_\alpha&=\psi^\beta C_{\beta\alpha}\,.
\end{align}

\paragraph{Data Availability Statement.} This article has no associated data or the data will not
be deposited.

\paragraph{Code Availability Statement.} This article has no associated code or the code will not
be deposited.

\bibliographystyle{fullsort.bst}
 
\bibliography{Draft}

\end{document}